\documentclass[aps,12pt,showkeys,nofootinbib]{revtex4}

\usepackage[english]{babel}
\usepackage{amsmath,amssymb,graphicx,tikz}
\usetikzlibrary{decorations.pathmorphing}
\usepackage[hidelinks]{hyperref}

\newcommand{\UV}{\mathrm{UV}}
\newcommand{\IR}{\mathrm{IR}}
\newcommand{\euv}{\epsilon_{\UV}}
\newcommand{\eir}{\epsilon_{\IR}}
\newcommand{\amp}{i\mathcal A}
\newcommand{\pol}{e^{*}_{ij}}
\newcommand{\dd}{\mathrm d}

\tikzset{rad/.style={green!50!black,thick,decorate,decoration={snake,amplitude=.65mm,segment length=2.6mm}},
 E/.style={blue!80!black,dashed,thick}, L/.style={red!80!black,densely dotted,very thick},
 bridge/.style={black,dashed,thick},route/.style={font=\footnotesize,inner sep=1pt}}
\newcommand{\worldline}[3]{%
 \draw[double,double distance=.85pt] (-.30,0)--(3.70,0);
 \foreach \x/\lab in {0/{#1},1.65/{#2},3.30/{#3}}{
 \fill (\x,0) circle (2.2pt) node[below=2pt,font=\small] {$\lab$};}}
\newcommand{\routelabel}[3]{\node[route,#2] at #1 {$#3$};}
\newcommand{\branchgraph}[3]{% inner static line, second source, panel
 \worldline{I,J}{L}{#2}
 \draw[rad] (0,0)--(1.65,1.65); \draw[rad] (1.65,1.65)--(1.65,2.60);
 \draw[#1] (2.475,.825)--(1.65,1.65);
 \draw[L] (1.65,0)--(2.475,.825); \draw[#2] (3.30,0)--(2.475,.825);
 \routelabel{(.83,.97)}{above left}{(\omega,\mathbf q)}
 \routelabel{(1.75,2.26)}{right}{(\omega,\mathbf k)}
 \routelabel{(2.14,1.39)}{right}{\mathbf k-\mathbf q}
 \routelabel{(1.97,.49)}{left}{\mathbf k-\mathbf p}
 \routelabel{(2.92,.51)}{right}{\mathbf p-\mathbf q}
 \node at (1.65,-.76) {#3};}
\newcommand{\quarticgraph}[2]{%
 \worldline{I,J}{L}{#1}
 \draw[rad] (0,0)--(1.65,1.65); \draw[rad] (1.65,1.65)--(1.65,2.60);
 \draw[L] (1.65,0)--(1.65,1.65); \draw[#1] (3.30,0)--(1.65,1.65);
 \routelabel{(.83,.97)}{above left}{(\omega,\mathbf q)}
 \routelabel{(1.75,2.26)}{right}{(\omega,\mathbf k)}
 \routelabel{(1.70,.34)}{right}{\mathbf k-\mathbf p}
 \routelabel{(2.69,.79)}{right}{\mathbf p-\mathbf q}
 \node at (1.65,-.76) {#2};}
\newcommand{\orderedgraph}[3]{%
 \worldline{I,J}{#1}{#2}
 \draw[rad] (0,0)--(.84,.84); \draw[rad] (.84,.84)--(1.65,1.65);
 \draw[rad] (1.65,1.65)--(1.65,2.60);
 \draw[#1] (1.65,0)--(.84,.84); \draw[#2] (3.30,0)--(1.65,1.65);
 \routelabel{(.46,.60)}{above left}{(\omega,\mathbf q)}
 \routelabel{(1.28,1.39)}{above left}{(\omega,\mathbf p)}
 \routelabel{(1.75,2.26)}{right}{(\omega,\mathbf k)}
 \routelabel{(1.34,.47)}{right}{\mathbf p-\mathbf q}
 \routelabel{(2.64,.88)}{right}{\mathbf k-\mathbf p}
 \node at (1.65,-.76) {#3};}

\usepackage[normalem]{ulem}
\usepackage{cancel}
\usepackage{comment}
\begin{document}
\title{Operator mixing in gravitational multipole renormalization}

\author{Gabriel Luz Almeida}
\email{galmeida@seu.edu.cn}
\affiliation{School of Physics \& Shing-Tung Yau Center, Southeast University, Nanjing 210096, China}

\author{Alan M\"{u}ller}
\email{alan.muller@unesp.br}
\affiliation{Instituto de F\'\i sica Te\'orica, UNESP - Universidade Estadual Paulista, S\~ao Paulo 01140-070, SP, Brazil}

\author{Stefano Foffa}
\email{stefano.foffa@unige.ch}
\affiliation{D\'epartement de Physique Th\'eorique and Gravitational Wave Science Center, Universit\'e de Gen\`eve, CH-1211 Geneva, Switzerland}

\author{Riccardo Sturani}
\email{riccardo.sturani@unesp.br}
\affiliation{Instituto de F\'\i sica Te\'orica, UNESP - Universidade Estadual Paulista, S\~ao Paulo 01140-070, SP, Brazil \\ ICTP South American Institute for Fundamental Research, Sao Paulo 01140-070, SP, Brazil}

\begin{abstract}
Gravitational radiation undergoing scattering with source stationary field
    is considered at next-to-next-to leading order in the coupling $G$. Such processes are characterized by ultraviolet divergences, which
    we compute for arbitrary mass and current multipoles at linear and quadratic
    order in angular momentum. The ultraviolet pole coefficients  are interpreted in the effective field theory approach as classical renormalization group running of the source multipoles and determine their logarithmic scaling, or anomalous dimension.
At fixed azimuthal number, mass and current multipoles of neighboring ranks mix at linear order in angular momentum, and multipoles of the same type whose ranks differ by two can mix at quadratic order.
\end{abstract}
\maketitle

\section{Introduction}

Among the several different new avenues that gravitational-wave (GW) observations of compact binary coalescences have opened up, testing of individual terms in the gravitational-wave phase in specific approximation schemes
is object of intense studies \cite{LIGOScientific:2026oim}.
For the binary neutron star GW170817 \cite{LIGOScientific:2017vwq}, the change in the inspiral rate due to tidal interactions measured  was used to constrain the tidal deformability of neutron stars~\cite{LIGOScientific:2018hze}.
The binary black hole signal GW250114 alone, the loudest GW event observed so far, which reached a network signal-to-noise ratio $\sim 76$ in the two LIGO detectors \cite{LIGOScientific:2014pky},
provided a test of the post-Newtonian (PN)\footnote{For a slowly moving, weakly bound binary, an $n$PN correction is of order $(v/c)^{2n}\sim [G M/(c^4r)]^n$
relative to the leading term, where $v$ is the relative orbital speed, $M$ the total mass, $r$ the binary separation and $G$ the Newton's constant in three spatial dimensions. Throughout this paper, we will use $c=1$.} expansion by constraining fractional deviations of
the waveform phase coefficients~\cite{LIGOScientific:2025wao}. For example, the 1.5PN phase coefficient in the absence of spin is due entirely to the scattering of radiation
by the mass monopole of the binary~\cite{Blanchet:1994ez} and its deviation from the General Relativity (GR) prediction has been constrained by a few percent.
Such measurements depend both on the signal loudness and on the accuracy of the predicted phase,
since an overlooked  phase contribution with the same frequency dependence as the effect being sought can bias its inferred magnitude.

For a binary on a quasicircular orbit, the evolution of the orbital phase
is determined by the binding energy and the GW luminosity through the balance equation \cite{Blanchet:2013haa}, relating the energy loss of the source to the gravitational-wave luminosity.
The phase accumulated during the inspiral of a compact binary can be efficiently measured with $O(1)$ precision over many orbital cycles via matched-filtering \cite{Helstrom:1968mf},
so that a small correction to the binding energy or to the rate of radiated energy can have an appreciable effect on the inferred binary parameters.

On the radiative side, the luminosity is known through 4.5PN and the dominant waveform mode through 4PN~\cite{Blanchet:2023sbv}. The 4.5PN luminosity includes a contribution from three successive scatterings off the mass monopole~\cite{Marchand:2016vox}, and the flux has also been compared with an independent calculation at second order in the mass ratio~\cite{Warburton:2024xnr}.
The conservative dynamics of two nonspinning point masses is known through 4PN from Hamiltonian, Fokker-action and effective-field-theory calculations~\cite{Damour:2014jta,Marchand:2017pir,Foffa:2019yfl}, as a consequence
  the phasing is known up to 4.5PN order \cite{Blanchet:2023bwj}.
  At 5PN, early results for circular orbits included the logarithm in the binding energy~\cite{Blanchet:2010zd,Blanchet:2019rjs} and the part of the effective radial potential linear in the symmetric mass ratio~\cite{Bini:2013rfa}.
  For generic orbits, the static $G^6$ potential was obtained independently by factorization and by direct five-loop integration~\cite{Foffa:2019hrb,Blumlein:2019zku}.
   Factorization also gave a subset of the velocity-dependent diagrams~\cite{Foffa:2020nqe}, and the full potential-region contribution was computed in Ref.~\cite{Blumlein:2020pyo}.
   The static part of the potential has been determined at 6PN and 7PN in \cite{Brunello:2025gpf,Brunello:2026anu} and up to 11PN in \cite{Liu:2026sib}.
    Independent information on the $G^5$ sector is available from the low-velocity expansion of post-Minkowskian scattering results~\cite{Bern:2025wyd,Driesse:2026qiz}.

  Radiation first contributes to the conservative dynamics through the 4PN mass-quadrupole tail \cite{Blanchet:1987wq}, i.e. the self-energy process in which radiation is emitted by the lowest order radiative multipole, the mass quadrupole, scattered by potential sourced by the total mass, and absorbed by the same radiative multipole.
  At 5PN its first PN correction is required, together with the leading mass-octupole and current-quadrupole tails~\cite{Foffa:2019eeb,Foffa:2021pkg,Almeida:2021xwn,Blumlein:2021txe,Henry:2023sdy}. A further contribution arises when quadrupole radiation scatters from the conserved angular momentum, according to fundamental processes analog to tail, but giving the local interaction often called the \emph{failed} tail~\cite{Foffa:2019eeb,Almeida:2023yia,Henry:2023sdy}.
  Nonlinear memory (i.e. emission, scattering, and absorption of mode sourced by radiative multipoles)
  and the iteration of the leading radiation-reaction force also enter the 5PN scattering problem~\cite{Almeida:2022jrv,Almeida:2024klb,Porto:2024cwd}. A reconstruction combining post-Newtonian, self-force and scattering information fixed the structure of the generic 5PN Hamiltonian up to two local coefficients~\cite{Bini:2019nra,Bini:2020wpo}. Values for both coefficients were subsequently obtained from the 5PN scattering dynamics with a Feynman prescription for its conservative part~\cite{Porto:2026fsd}. The 6PN and 7PN tail and memory terms are also known \cite{Almeida:2026clf,Brunello:2026mkv}.
The binary dynamics is also completely known up to the fourth post-Minkowskian order (4PM) \cite{Bern:2021yeh}, and partial 5PM results can be found in \cite{Driesse:2024xad}.

  The low-frequency sensitivity of the Einstein Telescope will allow the early inspiral to be followed over many cycles (up to $O(10^5)$ for binary neutron stars entering the detector bandwith at $6$Hz),
  while the highest signal-to-noise ratios, which are expected to reach $\sim 10^3$ \cite{ET:2025xjr} for nearby binaries,
  will make the late inspiral particularly informative about higher-order terms in the phase. Extending the point-particle phasing to 6PN order
  would help distinguish these terms from tidal effects, whose leading and next-to-leading quadrupolar contributions enter the neutron-star binary phase at 5PN and 6PN~\cite{Vines:2011ud},
  and reduce waveform uncertainties in tests of general relativity based on the measured phasing coefficients.

  In the PN regime the orbital separation is small compared with the radiation wavelength, making it convenient to define a \emph{near zone}, where the individual bodies are resolved,
  whereas at the wavelength scale, or in the \emph{far zone}, the binary can be described by a single source whose mass and current multipoles are fixed by \emph{matching}. The
  standard effective field theory realization of the PN approximation is the so-called non-relativistic-general-relativity (NRGR) \cite{Goldberger:2004jt}, which sets the framework for the
  computations whose results are presented in this paper.
  In the far zone effective action these moments couple to the electric and magnetic components of the curvature and their spatial derivatives,
  while the total energy and angular momentum (and eventually the linear momentum) source couple to stationary fields ~\cite{Goldberger:2009qd,Almeida:2026clf}.
  The small parameter of the multipole expansion is the ratio of source size to radiation wavelength, that is the source internal velocity.
  At any given multipole rank, successive scatterings from the stationary field can in turn be ordered in powers of $G$.
  At the level of a single scattering, the mass-tail contribution to the conservative action has been derived for the full tower of electric and magnetic multipoles~\cite{Almeida:2021xwn}.
  The corresponding angular-momentum tails (${\bf L}$) have been obtained at arbitrary multipole rank both for emission and for the effective action~\cite{Almeida:2023yia,Almeida:2026clf}.
  The mass- and ${\bf L}-$tails enter the perturbative description at different PN orders once the source is specialized to a bound binary:
  a mass insertion scales as $G E\omega\sim v^3$, whereas an angular-momentum insertion scales as $G |\mathbf L|\omega^2\sim v^5$.

The mass tail, appearing at $O(G)$ with respect to the leading-order waveform, has an \emph{infrared} pole
  which is part of a spurious infinite phase common to all multipoles, which drops out of all physical observables~\cite{Weinberg:1965nx,Goldberger:2009qd}.
  The tail-of-tail appears at $O(G^2)$, introducing an \emph{ultraviolet} divergence \cite{Goldberger:2009qd} which arises when the scattering points approach the unresolved source. The resulting ultraviolet pole is absorbed into the multipolar coupling,
  and independence of the waveform from the arbitrary matching scale fixes the coefficient of the logarithmic term.
  For two mass insertions, this logarithm was obtained for the mass quadrupole in the multipolar post-Minkowskian calculation~\cite{Blanchet:1997jj}, and its renormalization group (RG) interpretation was given in Ref.~\cite{Goldberger:2009qd}.
  For these mass--mass tail of tail, the ultraviolet poles and the resulting \emph{diagonal} running have been determined for electric and magnetic type multipoles of every rank~\cite{Almeida:2021jyt}.
  In combination with the mass correction from the mass tail-of-memory diagrams relating renormalization of the Bondi mass to radiative multipoles  \cite{Goldberger:2012kf},
  and an analog correction to the angular momentum \cite{Bernard:2017ktp},
  the running of the quadrupole also determines the sequence of leading logarithms in the circular binding energy~\cite{Blanchet:2019rjs}.

  In black-hole perturbation theory, tail factors have been resummed for radiation from a test mass in a Schwarzschild background~\cite{Fucito:2024wlg},
  and the anomalous scaling of multipoles has been related to the phase shifts for elastic GW scattering from a generic source~\cite{Ivanov:2025ozg}.
  When the stationary field is sourced by angular momentum, however, an emitted mass multipole can feed a current multipole of neighboring rank in a single,
  finite scattering~\cite{Almeida:2023yia,Almeida:2026clf}.

  In the present work, we originally compute divergent emission amplitudes when a second scattering is involved,
  for arbitrary mass and current multipoles with one mass and one angular-momentum insertion, or with two angular-momentum insertions.
  By projecting the waveform poles onto radiative multipoles of given rank and parity,
  each ultraviolet residue can be assigned to specific source moment whose coupling is then renormalized.
  With the polar axis along $\mathbf L$, the azimuthal number is preserved, but the RG equations couple mass and current moments of adjacent ranks for processes linear in $\mathbf L$.
  At quadratic order in angular momentum, moments of the same type whose ranks differ by two can also mix.
  Thus, for example, a source mass quadrupole can induce a radiative current octupole whose source counterpart may be vanishing, and vice-versa.

  In Sec.~\ref{sec:setup} the multipolar action and the result for emission amplitudes at leading order in the gravitational coupling are recalled.
  The new results for infrared and ultraviolet poles occurring at next-to-leading order in the coupling for one mass and one angular-momentum insertion, and for two angular-momentum insertions, are computed in Sec.~\ref{sec:poles}.
  In Sec.~\ref{sec:waveform} the waveform poles are projected onto the radiative multipoles and the coupled RG equations for the source moments are derived. The conclusions are collected in Sec.~\ref{sec:conclusions}.

\section{Setup}\label{sec:setup}
At distances large compared with its size, an isolated source of energy $E$ and angular momentum $\mathbf L$ can conveniently be described
by a multipolar action. The moments can be fixed by matching to the near-zone solution, however
  the far zone action can be derived in full generality without the need
  to specify the internal dynamics of the composite source endowed with multipole. With the mostly-plus metric and harmonic gauge fixing, the action reads~\cite{Almeida:2026clf,Amalberti:2023ohj}
\begin{align}
 S&=2\Lambda^2\!\int\dd^{d+1}x\,\sqrt{-g}
 \left({\cal R}-\tfrac12\Gamma_\mu\Gamma^\mu\right)+S_{\rm mult},\qquad
 \Lambda^{-2}\equiv 32\pi G_d,\nonumber\\
 S_{\rm mult}&\supseteq\int\dd t\,\bigg\{\frac{E}{2}h_{00}-\frac{L_{AB}}2 \omega_{0}^{AB}
 -\sum_{\ell\ge2}\left[c_I I^{ijL-2}\partial_{L-2}{\cal R}_{0i0j}
 +\frac{c_J}{2}J^{b|j\,L-2\,a}\partial_{L-2}{\cal R}_{0jab}\right]\bigg\}.
 \label{eq:action}
\end{align}
Here $\Gamma^\mu\equiv g^{\alpha\beta}\Gamma^\mu_{\alpha\beta}$, ${\omega_{\mu}^{AB}}\equiv e^A_\nu \nabla_{\mu}e^{B\nu}$, $c_I=1/\ell!$ and $c_J=2\ell/(\ell+1)!$.
A multi-index $L\equiv i_1\ldots i_\ell$ labels the $\ell$ symmetric-trace-free spatial indices of a multipole moment, with $L-s=i_1\ldots i_{\ell-s}$ and $n_L\equiv n_{i_1}\cdots n_{i_\ell}$ involving $\ell$ copies of the unit vector
$n$; $A$ and $B$ are local Lorentz indices. For $\ell=2$, the multi-index $L-2$ is empty. For the purposes of this work, all the terms in $S_{\rm mult}$ can be retained at linear order in $h_{\mu\nu}$, except for the angular momentum coupling, which is required up to quadratic order in $h_{\mu\nu}$ \cite{Porto:2005ac}. In dimensional regularization, the current moment is kept in its mixed-symmetry representation \cite{Henry:2021cek} throughout the integration in $d=3+\epsilon$ spatial dimensions. In the physical residues $J^{ijL-2}=\frac12\epsilon_{ab(i}J^{a|j\,L-2)\,b}$ and $L_i=\frac12\epsilon_{iab}L^{ab}$, with $\epsilon_{123}=1$.

Let $\mathbf k=\omega\mathbf n$ with $\omega>0$, and denote the outgoing transverse traceless polarization by $e^*_{ij}$. The Fourier convention for the outgoing wave is $e^{-i\omega t+i\mathbf k\cdot\mathbf x}$. For an STF source moment of rank $\ell$, the tree amplitude, including the external field normalization, is
\begin{equation}
 \amp_0=\frac{(-i)^{\ell-1}\omega^\ell}{2\Lambda}\,
 \pol\,n_{L-2}\big[c_I I_{ijL-2}+c_J\epsilon_{jsh}n_h J_{isL-2}\big].
 \label{eq:tree}
\end{equation}
For instance, electric quadrupole emission gives $-i\omega^2 e^*_{ij}I_{ij}/(4\Lambda)$. A single mass insertion gives the same infrared pole for both terms of Eq.~(\ref{eq:tree}),
\begin{equation}
 \left.\amp_E\right|_{\rm pole}=\frac{2iG E\omega}{\eir}\,\amp_0.
 \label{eq:phase}
\end{equation}
The pole in Eq.~(\ref{eq:phase}) is the first-order term in the phase factor $\exp(2iG E\omega/\eir)$ associated with long-range gravitational scattering~\cite{Weinberg:1965nx,Almeida:2021jyt}. This phase is common to all multipoles and cancels from the radiated energy spectrum. A single angular-momentum insertion is finite and can change the rank of the emitted multipole~\cite{Almeida:2026clf}.

\section{Pole parts of the emission amplitudes}\label{sec:poles}
\begin{figure}[htb]
\centering
\begin{tikzpicture}
 \begin{scope}\branchgraph{L}{E}{(a)}\end{scope}
 \begin{scope}[xshift=6.4cm]\quarticgraph{E}{(b)}\end{scope}
 \begin{scope}[yshift=-3.96cm]\orderedgraph{L}{E}{$(c_{LE})$}\end{scope}
 \begin{scope}[xshift=6.4cm,yshift=-3.96cm]\orderedgraph{E}{L}{$(c_{EL})$}\end{scope}
 \begin{scope}[yshift=-8.0cm]
 \worldline{I_{ij}}{E}{L}
 \draw[rad] (0,0) .. controls (.24,1.03) and (.76,1.45) .. (1.65,1.45);
 \draw[rad] (1.65,1.45) .. controls (2.45,1.45) and (3.04,1.03) .. (3.30,0);
 \draw[E] (1.65,0)--(1.65,1.45); \draw[rad] (3.30,0)--(4.12,1.22);
 \routelabel{(.70,1.55)}{above}{(\omega,\mathbf q)}
 \routelabel{(2.54,1.55)}{above}{(\omega,\mathbf p)}
 \routelabel{(4.04,.89)}{right}{(\omega,\mathbf k)}
 \routelabel{(1.71,.60)}{right}{\mathbf p-\mathbf q}
 \node at (1.65,-.76) {(I)};\end{scope}
 \begin{scope}[xshift=6.4cm,yshift=-8.0cm]
 \worldline{I_{ij}}{L}{E}
 \draw[rad] (0,0) .. controls (.27,1.32) and (1.36,1.32) .. (1.65,0);
 \draw[rad] (1.65,0)--(2.76,1.30); \draw[rad] (2.76,1.30)--(3.86,1.66);
 \draw[E] (3.30,0)--(2.76,1.30);
 \routelabel{(.80,1.12)}{above}{(\omega,\mathbf q)}
 \routelabel{(2.15,.29)}{right}{(\omega,\mathbf p)}
 \routelabel{(3.42,1.61)}{above}{(\omega,\mathbf k)}
 \routelabel{(3.13,.56)}{right}{\mathbf k-\mathbf p}
 \node at (1.65,-.76) {(II)};\end{scope}
\end{tikzpicture}
\caption{Mass--angular-momentum tails of tails. The wavy line are retarded propagators directed from the emitting multipoles ($I$,$J$) to the outgoing wave. Spatial momenta on the static branches are directed from the source towards the wave and carry zero frequency. The mass insertion $E$ is dashed (blue) and the angular-momentum insertion $\mathbf L$ is dotted (red). The contacts (I) and (II) contribute to the poles only for the mass quadrupole.}\label{fig:graphs}
\end{figure}
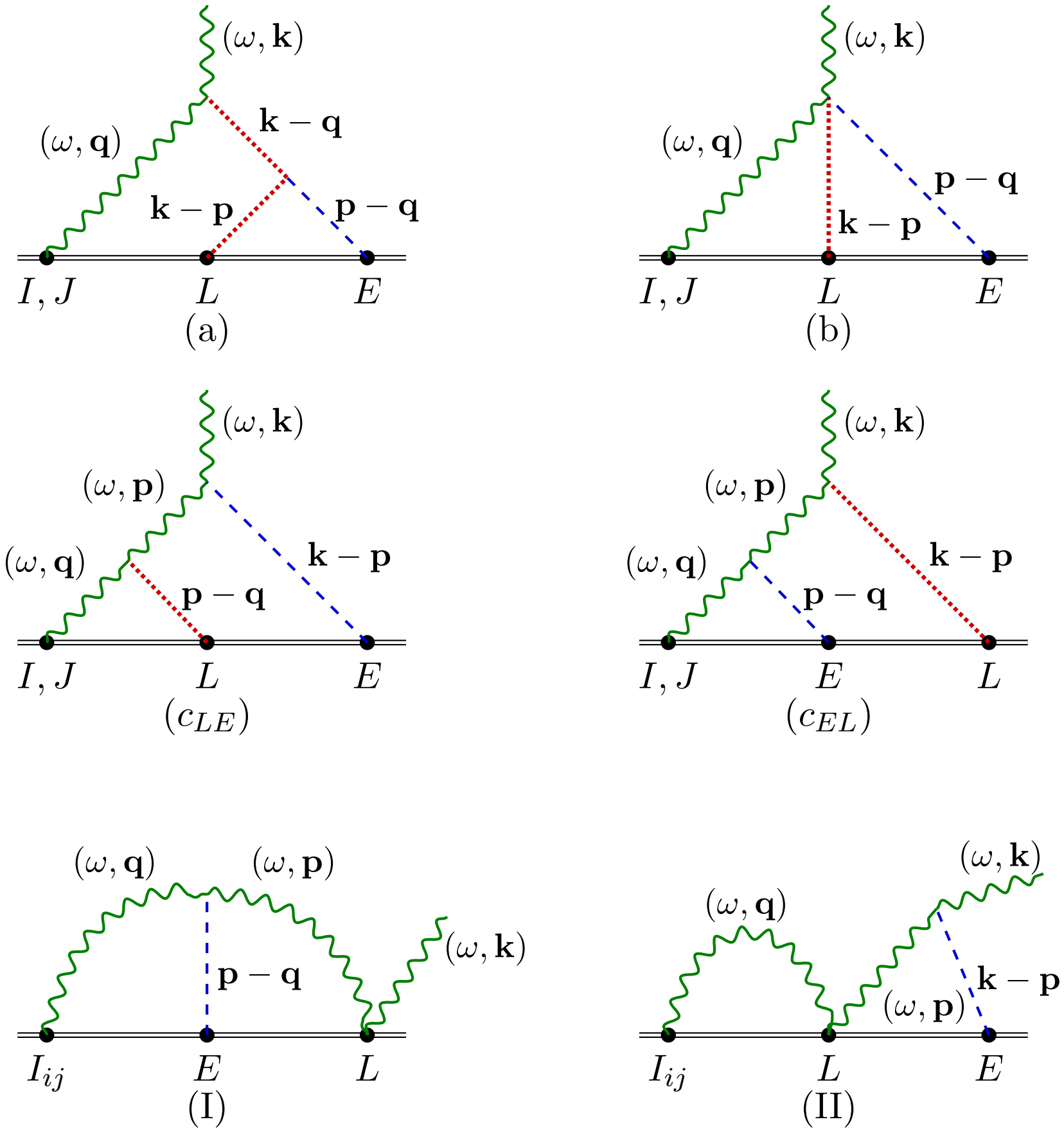

\subsection{One energy and one angular-momentum insertion}
With $\mathbf w\equiv\mathbf L\times\mathbf n$,
the sum of the graphs in Fig.~\ref{fig:graphs} for a radiating multipole of rank $\ell$ gives
\begin{align}
 \amp_{IE{\mathbf L}}\big|_{\rm pole}
 &=\frac{(-i)^{\ell-2} c_I G^2 E\omega^{\ell+3}}{\Lambda}\,\pol \nonumber\\[-2pt]
 &\quad\times\sum_{P=\UV,\IR}\frac{1}{\epsilon_P}
 \Big[C_{1}^{I,P} L^{aj}I_{iaL-2}n_{L-2}+C_{2}^{I,P} w_j I_{iL-1}n_{L-1}
 +C_{3}^{I,P} w_a I_{ijaL-3}n_{L-3}\Big],\label{eq:iel}\\
 \amp_{JE{\mathbf L}}\big|_{\rm pole}
 &=\frac{(-i)^{\ell-2} c_J G^2 E\omega^{\ell+3}}{\Lambda}\,\pol \nonumber\\[-2pt]
 &\quad\times\sum_{P=\UV,\IR}\frac{1}{\epsilon_P}
 \Big[C_{1}^{J,P}(\mathbf L\cdot\mathbf n)J_{ijL-2}n_{L-2}
 +C_{2}^{J,P} L_a J_{ijaL-3}n_{L-3}+C_{3}^{J,P} L_j J_{iL-1}n_{L-1}\Big].
 \label{eq:jel}
\end{align}
The coefficients $C_k^{I,P}$ and $C_k^{J,P}$ multiply the three tensor structures for mass and current emission, respectively. The structures containing $L-3$ occur only for $\ell\ge3$.

The IR pole arises when the mass insertion is the last scattering before the wave escapes to infinity. Only $(c_{LE})$ and the contact diagram (II) have this ordering, with (II) contributing only for the mass quadrupole. In the soft limit $\mathbf k-\mathbf p\to0$, the mass exchange multiplies the inner $\mathbf L$-tail amplitude by the same factor as in Eq.~(\ref{eq:phase}), so that for either $X=I,J$
\begin{equation*}
 \left.\amp_{XEL}\right|_{\rm IR\ pole}
 =\frac{2iG E\omega}{\eir}\,\amp_{XL},
\end{equation*}
where $\amp_{XL}$ is the finite amplitude for a single scattering off the angular-momentum field~\cite{Almeida:2026clf}, whose low-rank radiative moments are also given in Ref.~\cite{Faye:2014fra}. The IR pole thus contributes to the unobservable phase common to all multipoles~\cite{Weinberg:1965nx}.

The UV coefficients in Eq.~(\ref{eq:iel}) are
\begin{align}
 C_{1}^{I,\UV} &= \frac{2\big(10\ell^6+30\ell^5+19\ell^4-12\ell^3+61\ell^2+72\ell+1080\big)}{(\ell-1)\ell(\ell+1)(\ell+2)(2\ell-3)(2\ell-1)(2\ell+1)(2\ell+3)(2\ell+5)}, \nonumber\\[3pt]
 C_{2}^{I,\UV} &= \frac{6\big(5\ell^4+20\ell^3+38\ell^2+36\ell+40\big)}{\ell(\ell+1)(\ell+2)(2\ell-1)(2\ell+1)(2\ell+3)(2\ell+5)}, \nonumber\\[3pt]
 C_{3}^{I,\UV} &= -\frac{4(\ell-2)\big(10\ell^6+30\ell^5+43\ell^4+36\ell^3+127\ell^2+114\ell+585\big)}{(\ell-1)\ell(\ell+1)(\ell+2)(2\ell-3)(2\ell-1)(2\ell+1)(2\ell+3)(2\ell+5)}.
\end{align}
For current emission the corresponding UV coefficients in Eq.~(\ref{eq:jel}) are
\begin{align}
 C_{1}^{J,\UV} &= \frac{2\big(10\ell^6+30\ell^5+43\ell^4+24\ell^3+85\ell^2+18\ell+420\big)}{(\ell-1)\ell(\ell+1)(\ell+2)(2\ell-1)(2\ell+1)(2\ell+3)(2\ell+5)}, \nonumber\\[3pt]
 C_{2}^{J,\UV} &= -\frac{4(\ell-2)\big(10\ell^6+30\ell^5+43\ell^4+36\ell^3+127\ell^2+114\ell+585\big)}{(\ell-1)\ell(\ell+1)(\ell+2)(2\ell-3)(2\ell-1)(2\ell+1)(2\ell+3)(2\ell+5)}, \nonumber\\[3pt]
 C_{3}^{J,\UV} &= -\frac{2\big(10\ell^6+45\ell^5+88\ell^4+78\ell^3+79\ell^2+30\ell+300\big)}{(\ell-1)\ell(\ell+1)(\ell+2)(2\ell-1)(2\ell+1)(2\ell+3)(2\ell+5)}.
\end{align}
For the electric quadrupole, the contact diagrams (I) and (II) cancel the terms specific to this rank in the bulk diagrams, so that the general expressions for the pole coefficients extend continuously to $\ell=2$.

\subsection{Two angular-momentum insertions}
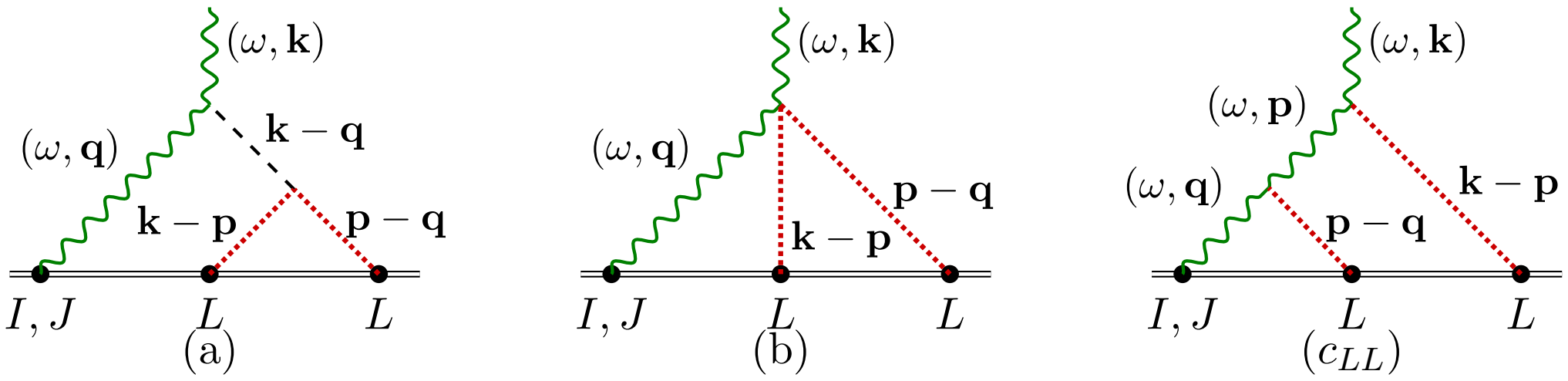
\begin{figure}[htb]
\centering
\begin{tikzpicture}[x=.88cm,y=.88cm]
 \begin{scope}\branchgraph{bridge}{L}{(a)}\end{scope}
 \begin{scope}[xshift=4.9cm]\quarticgraph{L}{(b)}\end{scope}
 \begin{scope}[xshift=9.8cm]\orderedgraph{L}{L}{$(c_{LL})$}\end{scope}
\end{tikzpicture}
\caption{Tails of tails with two angular-momentum insertions.}\label{fig:llgraphs}
\end{figure}

As expected, the IR poles vanish separately for each graph, for both mass and current emission. For a radiating multipole of rank $\ell$, the sum of the three graphs in Fig.~\ref{fig:llgraphs} gives
\begin{align}
 \amp_{I{\mathbf L}{\mathbf L}}\big|_{\rm pole} &=\frac{i(-i)^{\ell-2}c_IG^2\omega^{\ell+4}}{\Lambda}\,\pol \nonumber\\[-2pt]
 &\quad\times\frac{1}{\euv}\Big[D_{1}^{I} (\mathbf L\cdot\mathbf n)^2 I_{ijL-2}n_{L-2}+D_{2}^{I} (\mathbf L\cdot\mathbf n)L_j I_{iL-1}n_{L-1}\nonumber\\
 &\qquad +D_{3}^{I} L_i L_j I_{L}n_{L}+D_{4}^{I} (\mathbf L\cdot\mathbf n)L_a I_{ijaL-3}n_{L-3}\nonumber\\
 &\qquad +D_{5}^{I} L_j L_a I_{iaL-2}n_{L-2}+D_{6}^{I} L_a L_b I_{ijabL-4}n_{L-4}\Big],\label{eq:ill}\\
 \amp_{J{\mathbf L}{\mathbf L}}\big|_{\rm pole} &=\frac{i(-i)^{\ell-2}c_JG^2\omega^{\ell+4}}{\Lambda}\,\pol \epsilon_{jhs}n_h\nonumber\\[-2pt]
 &\quad\times\frac{1}{\euv}\Big[D_{1}^{J} (\mathbf L\cdot\mathbf n)^2 J_{isL-2}n_{L-2}+D_{2}^{J} (\mathbf L\cdot\mathbf n)L_s J_{iL-1}n_{L-1}\nonumber\\
 &\qquad +D_{3}^{J} L_i L_s J_{L}n_{L}+D_{4}^{J} (\mathbf L\cdot\mathbf n)L_a J_{isaL-3}n_{L-3}\nonumber\\
 &\qquad +D_{5}^{J} L_s L_a J_{iaL-2}n_{L-2}+D_{6}^{J} L_a L_b J_{isabL-4}n_{L-4}\Big].\label{eq:jll}
\end{align}
The coefficients $D_k^{I}$ and $D_k^{J}$ refer to the two angular-momentum insertions.
Defining
\[
\Pi_\ell\equiv\prod_{j=0}^{5}(2\ell+2j-3),
\]
we display below the UV coefficients for both electric and magnetic amplitudes.

The UV coefficients in Eq.~(\ref{eq:ill}) are
\begin{align}
D_1^I
&=
\frac{5\left(7\ell^7+29\ell^6+43\ell^5-49\ell^4-3734\ell^3+3008\ell^2-4848\ell+10080\right)}
{2\ell(\ell-1)(\ell+1)(\ell+2)\Pi_\ell},
\nonumber\\[6pt]
D_2^I
&=
-\frac{65\ell^7+310\ell^6+434\ell^5-188\ell^4-11701\ell^3+5368\ell^2-18228\ell+35280}
{\ell(\ell-1)(\ell+1)(\ell+2)\Pi_\ell},
\nonumber\\[6pt]
D_3^I
&=
\frac{65\ell^6+435\ell^5+1139\ell^4+1371\ell^3-5470\ell^2-4632\ell-20160}
{2\ell(\ell+1)(\ell+2)\Pi_\ell},
\nonumber\\[6pt]
D_4^I
&=
-\frac{15(\ell-2)\left(7\ell^6+33\ell^5+83\ell^4+167\ell^3-2262\ell^2-1892\ell-6720\right)}
{2\ell(\ell-1)(\ell+1)(\ell+2)\Pi_\ell},
\nonumber\\[6pt]
D_5^I
&=
\frac{65\ell^7+265\ell^6+329\ell^5-53\ell^4-11086\ell^3+10588\ell^2-15228\ell+60480}
{\ell(\ell-1)(\ell+1)(\ell+2)\Pi_\ell},
\nonumber\\[6pt]
D_6^I
&=
\frac{15(\ell-3)(\ell-2)\left(7\ell^6+21\ell^5+17\ell^4-\ell^3-2628\ell^2-2624\ell-8400\right)}
{2\ell(\ell-1)(\ell+1)(\ell+2)(2\ell-5)\Pi_\ell}.
\end{align}

The UV coefficients in Eq.~(\ref{eq:jll}) are
\begin{align}
D_1^J
&=-D_1^I-\frac{18900}{(\ell+3)\Pi_\ell},
\nonumber\\[6pt]
D_2^J
&=-D_2^I+\frac{7560(3\ell-2)}
{(\ell-1)(\ell+3)\Pi_\ell},
\nonumber\\[6pt]
D_3^J
&=-D_3^I-\frac{1260(5\ell^2-2\ell+3)}
{\ell(\ell-1)(\ell+3)\Pi_\ell},
\nonumber\\[6pt]
D_4^J
&=-D_4^I+\frac{41580}{(\ell+3)\Pi_\ell},
\nonumber\\[6pt]
D_5^J
&=-D_5^I-\frac{22680}{(\ell+3)\Pi_\ell},
\nonumber\\[6pt]
D_6^J
&=-D_6^I-\frac{41580(\ell-3)}
{(\ell+3)(2\ell-5)\Pi_\ell}.
\end{align}

At $\ell=2$ only the first, second, third and fifth structures occur. The fourth enters at $\ell=3$ and the sixth at $\ell=4$.

The results for the amplitudes above were obtained using the integral results and UV/IR pole separation of Ref.~\cite{Almeida:2026qen}.

\section{Renormalization group flow of the source multipoles}\label{sec:waveform}
\subsection{Waveform and its decomposition into radiative multipoles}
The emission amplitudes in Sec.~\ref{sec:poles} are amputated, so the external graviton line must be restored with retarded boundary conditions to obtain the waveform. Let $i\mathcal A_{ab}(\omega,\mathbf k)$ denote the amputated tensor before contraction with the outgoing polarization, so that on shell $i\mathcal A=e^*_{ab}\,i\mathcal A_{ab}(\omega,\omega\mathbf n)$. For an observer at $\mathbf x=R\mathbf n$, the spatial Fourier integral over the external momentum gives, to leading order at large $R$,
\begin{equation*}
 \int\!\frac{\dd^3\mathbf k}{(2\pi)^3}\,
 \frac{e^{i\mathbf k\cdot R\mathbf n}\,\mathcal A_{ab}(\omega,\mathbf k)}
      {\mathbf k^2-(\omega+i0)^2}
 \ \simeq\ \frac{e^{i\omega R}}{4\pi R}\,\mathcal A_{ab}(\omega,\omega\mathbf n).
\end{equation*}
The outgoing pole thus puts the amplitude on shell, while its propagation phase combines with $e^{-i\omega t}$ in the inverse Fourier transform to give the retarded time $u=t-R$. With the field normalization of Eq.~(\ref{eq:action}), the radiative metric is
\begin{equation*}
 h_{ij}^{\rm TT}(t,R\mathbf n)
 \simeq\frac{\Lambda_{ij,ab}(\mathbf n)}{4\pi\Lambda R}
 \int_{-\infty}^{\infty}\!\frac{\dd\omega}{2\pi}\,
 e^{-i\omega u}\,\mathcal A_{ab}(\omega,\omega\mathbf n),
\end{equation*}
where $\Lambda_{ij,ab}=P_{i(a}P_{b)j}-P_{ij}P_{ab}/2$ is the TT projector, $P_{ij}=\delta_{ij}-n_i n_j$, and the scalar normalization satisfies $\Lambda^{-2}=32\pi G$ in three spatial dimensions. For the tree-level mass quadrupole, Eq.~(\ref{eq:tree}) gives $\mathcal A_{ab}=-\omega^2 I_{ab}(\omega)/(4\Lambda)$, so the frequency integral yields $h_{ij}^{\rm TT}=2G\Lambda_{ij,ab}I^{(2)}_{ab}(u)/R$. The same construction gives the waveform pole from the ultraviolet parts of Eqs.~(\ref{eq:iel}), (\ref{eq:jel}), (\ref{eq:ill}) and (\ref{eq:jll}).

Let $q$ denote the output rank and $Q$ the corresponding multi-index. In terms of the radiative moments the waveform reads
\begin{equation}
 h_{ij}^{\rm TT}=\frac{4G}{R}\Lambda_{ij,ab}
 \sum_{q\ge2}\frac{n_{Q-2}}{q!}
 \left[{\cal U}_{abQ-2}+\frac{2q}{q+1}\epsilon_{bsh}n_h{\cal V}_{asQ-2}\right].
 \label{eq:hUV}
\end{equation}
At tree level $\mathcal U_Q=I_Q^{(q)}$ and $\mathcal V_Q=J_Q^{(q)}$. The pole in each radiative moment is obtained by projecting the waveform onto STF tensors of rank $q$,
\begin{align}
 {\cal U}_{ijQ-2}\big|_{\UV}
 &=\frac{R}{4G}\frac{2q(q-1)(2q+1)!!}{(q+1)(q+2)}
 \int\frac{\dd\Omega}{4\pi}\,
 \mathrm{STF}_{ijQ-2}\!\left[n_{Q-2}h_{ij}^{\rm TT}\big|_{\UV}\right],\nonumber\\
 {\cal V}_{ijQ-2}\big|_{\UV}
 &=\frac{R}{4G}\frac{(q-1)(2q+1)!!}{q+2}
 \int\frac{\dd\Omega}{4\pi}\,
 \mathrm{STF}_{ijQ-2}\!\left[n_{Q-2}\epsilon_{bjh}n_h h_{ib}^{\rm TT}\big|_{\UV}\right].
 \label{eq:extract}
\end{align}
The unobservable infrared phase common to all multipoles is factored out throughout this section, so that only ultraviolet poles are retained in the waveform and its radiative multipoles.

For one mass and one angular-momentum insertion the projection gives up to three output ranks for each input. The same-rank terms, in retarded time, are
\begin{equation}
\begin{aligned}
  \left.\mathcal U_{iL-1}\right|_{IE{\mathbf L}}&=\frac{G^2 E}{2\euv}\,\beta^{E{\mathbf L}}_{\ell}\,L_{a\langle i}I^{(\ell+3)}_{L-1\rangle a},\\
  \left.\mathcal V_{iL-1}\right|_{JE{\mathbf L}}&=\frac{G^2 E}{2\euv}\,\beta^{E{\mathbf L}}_{\ell}\,L_{a\langle i}J^{(\ell+3)}_{L-1\rangle a},\\
  \beta^{E{\mathbf L}}_{\ell}&=
  \frac{8(5\ell^6+15\ell^5+14\ell^4+3\ell^3+17\ell^2+18\ell+108)}
  {(\ell-1)\ell(\ell+1)^2(\ell+2)(2\ell-1)(2\ell+1)(2\ell+3)}.
\end{aligned}
\label{eq:uvsame}
\end{equation}
A mass moment also produces current moments of ranks $\ell+1$ and $\ell-1$, and conversely for a current input.
The coefficient $\beta^{XY,E\mathbf L}_{q,\ell}$ denotes the contribution
of a source moment of type $Y$ and rank $\ell$ to a radiative moment
of type $X$ and rank $q$. Thus $\beta^{JI,E\mathbf L}_{\ell+1,\ell}$
couples a source mass moment of rank $\ell$ to a radiative current moment
of rank $\ell+1$. The same index ordering is used below for the $\mathbf L\mathbf L$ case and for
anomalous-dimension matrix.
The rank-$\ell+1$ poles are
\begin{equation}
\begin{aligned}
  \left.\mathcal V_{iL}\right|_{IE{\mathbf L}}&=\frac{G^2 E}{2\euv}\,\beta^{JI,E{\mathbf L}}_{\ell+1,\ell}\,L_{\langle i}I^{(\ell+3)}_{L\rangle},\\
  \left.\mathcal U_{iL}\right|_{JE{\mathbf L}}&=\frac{G^2 E}{2\euv}\,\beta^{IJ,E{\mathbf L}}_{\ell+1,\ell}\,L_{\langle i}J^{(\ell+3)}_{L\rangle},\\
  \beta^{JI,E{\mathbf L}}_{\ell+1,\ell}&=\frac{12(5\ell^4+20\ell^3+38\ell^2+36\ell+40)}{\ell(\ell+1)(2\ell-1)(2\ell+1)(2\ell+3)(2\ell+5)},\\
  \beta^{IJ,E{\mathbf L}}_{\ell+1,\ell}&=-\frac{48(5\ell^4+20\ell^3+38\ell^2+36\ell+40)}{(\ell+1)(\ell+2)(2\ell-1)(2\ell+1)(2\ell+3)(2\ell+5)},
\end{aligned}
\label{eq:raise}
\end{equation}
while the rank-$\ell-1$ poles are
\begin{equation}
\begin{aligned}
  \left.\mathcal V_{L-1}\right|_{IE{\mathbf L}}&=\frac{G^2 E}{2\euv}\,\beta^{JI,E{\mathbf L}}_{\ell-1,\ell}\,L_a I^{(\ell+3)}_{aL-1},\\
  \left.\mathcal U_{L-1}\right|_{JE{\mathbf L}}&=\frac{G^2 E}{2\euv}\,\beta^{IJ,E{\mathbf L}}_{\ell-1,\ell}\,L_a J^{(\ell+3)}_{aL-1},\\
  \beta^{JI,E{\mathbf L}}_{\ell-1,\ell}&=-\frac{(\ell-2)(\ell+2)}{4(\ell-1)^2\ell(2\ell+1)}\,\beta^{IJ,E{\mathbf L}}_{\ell,\ell-1},\\
  \beta^{IJ,E{\mathbf L}}_{\ell-1,\ell}&=-\frac{4(\ell-2)(\ell+2)}{\ell(\ell+1)^2(2\ell+1)}\,\beta^{JI,E{\mathbf L}}_{\ell,\ell-1}.
\end{aligned}
\label{eq:lower}
\end{equation}

For two angular-momentum insertions, $L_aL_b$ decomposes into its trace and a rank-two STF tensor. All moments below are evaluated at retarded time $u$. The trace contributes only at the input rank $\ell$, whereas the STF part can shift the rank by up to two. Parity then fixes the type of the output moment. For $q=\ell$ the two independent contractions give
\begin{equation}
\begin{aligned}
  \left.\mathcal U_{iL-1}\right|_{I{\mathbf L}{\mathbf L}}
  &=\frac{G^2}{2\euv}\left[\beta^{I,{\mathbf L}{\mathbf L};A}_{\ell}\,|\mathbf L|^2 I^{(\ell+4)}_{iL-1}
  +\beta^{I,{\mathbf L}{\mathbf L};B}_{\ell}\,L_a L_{\langle i} I^{(\ell+4)}_{L-1\rangle a}\right],\\
  \left.\mathcal V_{iL-1}\right|_{J{\mathbf L}{\mathbf L}}
  &=\frac{G^2}{2\euv}\left[\beta^{J,{\mathbf L}{\mathbf L};A}_{\ell}\,|\mathbf L|^2 J^{(\ell+4)}_{iL-1}
  +\beta^{J,{\mathbf L}{\mathbf L};B}_{\ell}\,L_a L_{\langle i} J^{(\ell+4)}_{L-1\rangle a}\right].
\end{aligned}
\label{eq:llsame}
\end{equation}
The coefficients obtained from the $D_k$ of the corresponding amplitudes in Eqs.~(\ref{eq:ill}) and~(\ref{eq:jll}) are
{\small
\begin{equation}
\begin{aligned}
  \beta^{I,{\mathbf L}{\mathbf L};B}_{\ell}&=\frac{18(\ell-3)(\ell+4)(15\ell^6+45\ell^5+171\ell^4+267\ell^3-346\ell^2-472\ell-1080)}{(\ell-1)\ell(\ell+1)^2(\ell+2)(2\ell-3)(2\ell-1)(2\ell+1)(2\ell+3)^2(2\ell+5)},\\
  \beta^{I,{\mathbf L}{\mathbf L};A}_{\ell}&=-\frac{1}{3}\beta^{I,{\mathbf L}{\mathbf L};B}_{\ell}-\frac{4(5\ell^6+15\ell^5-\ell^4-27\ell^3-64\ell^2-48\ell-720)}{(\ell-1)\ell(\ell+1)(\ell+2)(2\ell-3)(2\ell-1)(2\ell+1)(2\ell+3)(2\ell+5)},\\
  \beta^{J,{\mathbf L}{\mathbf L};A}_{\ell}&=\beta^{I,{\mathbf L}{\mathbf L};A}_{\ell}-\frac{25200}{(\ell+1)(2\ell-3)(2\ell-1)(2\ell+1)(2\ell+3)^2(2\ell+5)},\\
  \beta^{J,{\mathbf L}{\mathbf L};B}_{\ell}&=\beta^{I,{\mathbf L}{\mathbf L};B}_{\ell}+\frac{75600}{(\ell+1)(2\ell-3)(2\ell-1)(2\ell+1)(2\ell+3)^2(2\ell+5)}-\frac{16}{5}\delta_{\ell 2}.
\end{aligned}
\end{equation}
}
For $\ell=2$ the $D_4$ term is omitted because its tensor structure requires three indices on the input moment.

An odd shift in rank converts a mass moment into a current moment, or a current moment into a mass moment. The rank-$\ell+1$ poles are
\begin{equation}
\begin{aligned}
  \left.\mathcal V_{ijL-1}\right|_{I{\mathbf L}{\mathbf L}}
  &=\frac{G^2}{2\euv}\,\beta^{JI,{\mathbf L}{\mathbf L}}_{\ell+1,\ell}\,\epsilon_{ab\langle i} L_a L_j I^{(\ell+4)}_{L-1\rangle b},\\
  \left.\mathcal U_{ijL-1}\right|_{J{\mathbf L}{\mathbf L}}
  &=\frac{G^2}{2\euv}\,\beta^{IJ,{\mathbf L}{\mathbf L}}_{\ell+1,\ell}\,\epsilon_{ab\langle i} L_a L_j J^{(\ell+4)}_{L-1\rangle b},\\
  \beta^{JI,{\mathbf L}{\mathbf L}}_{\ell+1,\ell}
  &=\frac{12(\ell+4)(5\ell^4-5\ell^3+52\ell^2+14\ell+60)}
  {\ell(\ell-1)(\ell+1)(\ell+2)(2\ell-1)(2\ell+1)(2\ell+3)(2\ell+5)},\\
  \beta^{IJ,{\mathbf L}{\mathbf L}}_{\ell+1,\ell}
  &=-\frac{48(\ell-2)(5\ell^4+45\ell^3+202\ell^2+414\ell+360)}
  {(\ell+1)(\ell+2)^2(\ell+3)(2\ell-1)(2\ell+1)(2\ell+3)(2\ell+5)},
\end{aligned}
\end{equation}
while the rank-$\ell-1$ poles are
\begin{equation}
\begin{aligned}
  \left.\mathcal V_{iL-2}\right|_{I{\mathbf L}{\mathbf L}}
  &=\frac{G^2}{2\euv}\,\beta^{JI,{\mathbf L}{\mathbf L}}_{\ell-1,\ell}\,\epsilon_{ab\langle i} L_a L_c I^{(\ell+4)}_{L-2\rangle bc},\\
  \left.\mathcal U_{iL-2}\right|_{J{\mathbf L}{\mathbf L}}
  &=\frac{G^2}{2\euv}\,\beta^{IJ,{\mathbf L}{\mathbf L}}_{\ell-1,\ell}\,\epsilon_{ab\langle i} L_a L_c J^{(\ell+4)}_{L-2\rangle bc},\\
  \beta^{JI,{\mathbf L}{\mathbf L}}_{\ell-1,\ell}&=-\frac{(\ell-2)(\ell+2)}{4(\ell-1)^2\ell(2\ell+1)}\,\beta^{IJ,{\mathbf L}{\mathbf L}}_{\ell,\ell-1},\\
  \beta^{IJ,{\mathbf L}{\mathbf L}}_{\ell-1,\ell}&=-\frac{4(\ell-2)(\ell+2)}{\ell(\ell+1)^2(2\ell+1)}\,\beta^{JI,{\mathbf L}{\mathbf L}}_{\ell,\ell-1}.
\end{aligned}
\end{equation}
An even shift in rank preserves the type of the input moment. At rank $\ell+2$ the two angular momenta supply the additional free indices, giving
\begin{equation}
\begin{aligned}
  \left.\mathcal U_{ijL}\right|_{I{\mathbf L}{\mathbf L}}
  &=\frac{G^2}{2\euv}\,\beta^{I,{\mathbf L}{\mathbf L}}_{\ell+2,\ell}\,L_{\langle i} L_j I^{(\ell+4)}_{L\rangle},\\
  \left.\mathcal V_{ijL}\right|_{J{\mathbf L}{\mathbf L}}
  &=\frac{G^2}{2\euv}\,\beta^{J,{\mathbf L}{\mathbf L}}_{\ell+2,\ell}\,L_{\langle i} L_j J^{(\ell+4)}_{L\rangle},\\
  \beta^{I,{\mathbf L}{\mathbf L}}_{\ell+2,\ell}
  &=\frac{6(5\ell^4+30\ell^3+59\ell^2+42\ell+368)}{(2\ell-1)(2\ell+1)(2\ell+3)(2\ell+5)(2\ell+7)},\\
  \beta^{J,{\mathbf L}{\mathbf L}}_{\ell+2,\ell}
  &=\frac{6(\ell-2)(\ell+5)(5\ell^4+30\ell^3+109\ell^2+192\ell+168)}
  {(\ell+1)(\ell+2)(2\ell-1)(2\ell+1)(2\ell+3)(2\ell+5)(2\ell+7)}.
\end{aligned}
\end{equation}
For $\ell\ge4$ both angular momenta can instead be contracted with the multipole indices, giving the rank-$\ell-2$ poles
\begin{equation}
\begin{aligned}
  \left.\mathcal U_{L-2}\right|_{I{\mathbf L}{\mathbf L}}
  &=\frac{G^2}{2\euv}\,\beta^{I,{\mathbf L}{\mathbf L}}_{\ell-2,\ell}\,L_a L_b I^{(\ell+4)}_{abL-2},\\
  \left.\mathcal V_{L-2}\right|_{J{\mathbf L}{\mathbf L}}
  &=\frac{G^2}{2\euv}\,\beta^{J,{\mathbf L}{\mathbf L}}_{\ell-2,\ell}\,L_a L_b J^{(\ell+4)}_{abL-2},\\
  \beta^{I,{\mathbf L}{\mathbf L}}_{\ell-2,\ell}
  &=\frac{(\ell-3)(\ell-2)(\ell+1)(\ell+2)}{(\ell-1)^3\ell^3(2\ell-1)(2\ell+1)}\,\beta^{I,{\mathbf L}{\mathbf L}}_{\ell,\ell-2},\\
  \beta^{J,{\mathbf L}{\mathbf L}}_{\ell-2,\ell}
  &=\frac{(\ell-3)(\ell+2)}{(\ell-2)(\ell-1)\ell(\ell+1)(2\ell-1)(2\ell+1)}\,\beta^{J,{\mathbf L}{\mathbf L}}_{\ell,\ell-2}.
\end{aligned}
\end{equation}
For example, a source mass quadrupole can generate a radiative mass quadrupole, current octupole and mass hexadecapole. For a current quadrupole both rank-raising coefficients vanish at $\ell=2$, so that only the current quadrupole survives.

For the mixed $E{\mathbf L}$ interaction, the mass-quadrupole pole reproduces the matching-scale dependence of Eq.~(6.6b) of Ref.~\cite{Trestini:2023wwg} used in the 4PN quasicircular waveform~\cite{Blanchet:2023sbv}, while twice the same-rank residue relative to the tree moment in Eq.~(\ref{eq:uvsame}) reproduces the term linear in angular momentum in Eq.~(23) of Ref.~\cite{Ivanov:2025ozg}.
Tail factors have also been obtained for Schwarzschild waveforms in the extreme mass-ratio limit~\cite{Fucito:2024wlg}. The waveform pole from two insertions $\mathbf L$ for generic source moments has been computed here for the first time.

For a quasicircular binary with orbital angular momentum ${\mathbf L}_{\rm orb}$, the factors $G E\omega$ and $G |{\mathbf L}_{\rm orb}|\omega^2$ count as $v^3$ and $v^5$, respectively. Relative to leading emission from the same source multipole, the orbital $E{\mathbf L}$ interaction therefore enters the waveform at 4PN ($v^8$), while the orbital ${\mathbf L}{\mathbf L}$ interaction enters at 5PN ($v^{10}$). The $E{\mathbf L}$ poles mixing the mass octupole $I_{ijk}$ and the current quadrupole $J_{ij}$ are computed here for the first time. Since these two channels first contribute to the total energy flux at relative 1PN, their orbital $E{\mathbf L}$ corrections enter the flux at 5PN.

\subsection{Renormalization group flow}\label{sec:rg}
The counterterms are most simply organized in terms of spherical components. For an STF moment $I_L$ of rank $\ell$ we define
\begin{equation}
 I_{\ell m}=\int\dd\Omega\,Y^*_{\ell m}(\mathbf n)\,I_L n_L
 \qquad\Longleftrightarrow\qquad
 I_L n_L=\sum_{m=-\ell}^{\ell}I_{\ell m}\,Y_{\ell m}(\mathbf n),
 \label{eq:Ilm}
\end{equation}
and analogously $J_{\ell m}$, $\mathcal U_{\ell m}$ and $\mathcal V_{\ell m}$. We choose the polar axis along the angular momentum of the source, $L_a=|\mathbf L|\,\delta_{az}$. Since $E$ and $\mathbf L$ are the only background quantities, the counterterms are invariant under rotations about $\mathbf L$ and therefore conserve $m$.

A pole in a radiative moment of rank $\ell$ is absorbed into the corresponding source moment through the leading-order
relation $\mathcal U_{\ell m}=(-i\omega)^{\ell} I_{\ell m}$ or $\mathcal V_{\ell m}=(-i\omega)^{\ell} J_{\ell m}$.
Collecting the source moments at fixed $(\omega,m)$ into a column $\boldsymbol Q$, the minimal-subtraction relation can be written to this order as
\begin{equation}
 \boldsymbol Q_{\rm B}=\boldsymbol Q(\mu)
 -\frac{\boldsymbol\gamma\,\boldsymbol Q(\mu)}{2\euv}\,,
\end{equation}
where each entry of the anomalous-dimension matrix $\boldsymbol\gamma$ is twice the corresponding residue in source-moment normalization. Scale independence of $\boldsymbol Q_{\rm B}$ then gives $\dd\boldsymbol Q/\dd\ln\mu=\boldsymbol\gamma\,\boldsymbol Q$ through this order~\cite{Almeida:2021jyt}.

For the $E\mathbf{L}$ and $\mathbf{L}\mathbf{L}$ contributions obtained here the two rows of the flow equation read schematically
\begin{equation}
  \frac{\dd}{\dd\ln\mu}
  \begin{pmatrix}
    I_{qm} \\ J_{qm}
  \end{pmatrix}
  =
  \sum_{|q-\ell|\leq 2}
  \begin{pmatrix}
    \gamma^{II}_{q,\ell;m} & \gamma^{IJ}_{q,\ell;m} \\
    \gamma^{JI}_{q,\ell;m} & \gamma^{JJ}_{q,\ell;m}
  \end{pmatrix}
  \begin{pmatrix}
    I_{\ell m} \\ J_{\ell m}
  \end{pmatrix}.
  \label{eq:multipoleflow}
  \end{equation}

The first index pair on each $\gamma$ specifies the output and input types, in that order, and only ranks $\ell,q\ge\max(2,|m|)$ are included. Both interactions can contribute to the diagonal entries and to the couplings between mass and current moments of adjacent ranks, whereas a shift by two comes only from ${\mathbf L}{\mathbf L}$ and preserves the type of moment. Including the mass-mass-tail-of-tail discussed in  Ref.~\cite{Almeida:2021jyt}, each entry of $\boldsymbol\gamma$ is the sum of $EE$, $E\mathbf L$ and $\mathbf L\mathbf L$ contributions. The $EE$ interaction contributes only to the diagonal, with the same value for mass and current moments and for every $m$,
\begin{equation}
 \gamma^{II}_{\ell\ell;m}\big|_{EE}= \gamma^{JJ}_{\ell\ell;m}\big|_{EE}=\beta^{EE}_\ell\,G^2E^2\omega^2,\qquad
 \beta^{EE}_\ell=-\frac{2(15\ell^4+30\ell^3+28\ell^2+13\ell+24)}{\ell(\ell+1)(2\ell-1)(2\ell+1)(2\ell+3)},
 \label{eq:gammaEE}
\end{equation}
which is Eqs.~(28) and~(29) of Ref.~\cite{Almeida:2021jyt} with $r=\ell-2$; for $\ell=2$ it reduces to the quadrupole value $-214/105$~\cite{Blanchet:1997jj,Goldberger:2009qd}. For the $E\mathbf L$ interaction, Eqs.~(\ref{eq:uvsame})--(\ref{eq:lower}) give
\begin{equation}
\begin{aligned}
 \gamma^{XX}_{\ell\ell;m}\big|_{E\mathbf L}&=\frac{m}{\ell}\,\beta^{E\mathbf L}_\ell\,G^2E|\mathbf L|\,\omega^3,\\
 \gamma^{XY}_{\ell+1,\ell;m}\big|_{E\mathbf L}&=-\alpha_{\ell+1,m}\,\beta^{XY,E\mathbf L}_{\ell+1,\ell}\,G^2E|\mathbf L|\,\omega^2,\\
 \gamma^{XY}_{\ell-1,\ell;m}\big|_{E\mathbf L}&=\frac{2\ell+1}{\ell}\,\alpha_{\ell m}\,\beta^{XY,E\mathbf L}_{\ell-1,\ell}\,G^2E|\mathbf L|\,\omega^4,
\end{aligned}
\label{eq:gammaEL}
\end{equation}
with $XX=\{II,JJ\}$, $XY=\{IJ, JI\}$.
For the $\mathbf L\mathbf L$ interaction the poles that follow Eq.~(\ref{eq:llsame}) give
\begin{equation}
\begin{aligned}
 \gamma^{XX}_{\ell\ell;m}\big|_{\mathbf L\mathbf L}&=\Big[\beta^{X,\mathbf L\mathbf L;A}_\ell+\frac{\ell^2-m^2}{\ell(2\ell-1)}\,\beta^{X,\mathbf L\mathbf L;B}_\ell\Big]G^2|\mathbf L|^2\omega^4,\\
 \gamma^{XY}_{\ell+1,\ell;m}\big|_{\mathbf L\mathbf L}&=\frac{m}{\ell}\,\alpha_{\ell+1,m}\,\beta^{XY,\mathbf L\mathbf L}_{\ell+1,\ell}\,G^2|\mathbf L|^2\omega^3,\\
 \gamma^{XY}_{\ell-1,\ell;m}\big|_{\mathbf L\mathbf L}&=-\frac{m(2\ell+1)}{\ell(\ell-1)}\,\alpha_{\ell m}\,\beta^{XY,\mathbf L\mathbf L}_{\ell-1,\ell}\,G^2|\mathbf L|^2\omega^5,\\
 \gamma^{XX}_{\ell+2,\ell;m}\big|_{\mathbf L\mathbf L}&=-\alpha_{\ell+1,m}\,\alpha_{\ell+2,m}\,\beta^{X,\mathbf L\mathbf L}_{\ell+2,\ell}\,G^2|\mathbf L|^2\omega^2,\\
 \gamma^{XX}_{\ell-2,\ell;m}\big|_{\mathbf L\mathbf L}&=-\frac{(2\ell-1)(2\ell+1)}{\ell(\ell-1)}\,\alpha_{\ell m}\,\alpha_{\ell-1,m}\,\beta^{X,\mathbf L\mathbf L}_{\ell-2,\ell}\,G^2|\mathbf L|^2\omega^6,
\end{aligned}
\label{eq:gammaLL}
\end{equation}
with
\begin{equation}
 \alpha_{\ell m}=\sqrt{\frac{\ell^2-m^2}{(2\ell-1)(2\ell+1)}}\,.
\end{equation}
Note that while tail-of-tail terms up to linear order in $\mathbf L$ are universal, and respect the electric-magnetic duality, terms quadratic in $\mathbf L$ are not universal, e.g. they give spin-induced multipoles and renormalize them \cite{Ivanov:2025ozg}.

The factors in Eqs.~(\ref{eq:gammaEL}) and~(\ref{eq:gammaLL}) follow from Eq.~(\ref{eq:Ilm}), with each time derivative contributing $-i\omega$. Contracted with $n_L$, the structures $L_{a\langle i}X_{L-1\rangle a}$ and $\epsilon_{ab\langle i}L_aX_{\ldots\rangle b}$ act as $-(|\mathbf L|/\ell)\,\partial_\phi$ on $X_Ln_L$ and therefore produce the factors of $m$, while $\mathbf L\cdot\mathbf n$ and $L_a\partial_a$ produce the coefficients in $\cos\theta\,Y_{\ell m}=\alpha_{\ell+1,m}Y_{\ell+1,m}+\alpha_{\ell m}Y_{\ell-1,m}$ and $\partial_z(r^\ell Y_{\ell m})=(2\ell+1)\alpha_{\ell m}r^{\ell-1}Y_{\ell-1,m}$. The diagonal $E\mathbf L$ entries have the form compared with Ref.~\cite{Ivanov:2025ozg} in the preceding subsection. Since $\alpha_{\ell m}=0$ for $|m|=\ell$, the restriction $q\ge|m|$ is automatic. The $\mathbf L\mathbf L$ couplings between mass and current moments are odd functions of
 $m$ and vanish for $m=0$, whereas the diagonal $\mathbf L\mathbf L$ entries depend only on $m^2$.

The off-diagonal entries express \emph{operator mixing} in the multipolar action. For example, a pole sourced by $I_{2m}$ in the radiative current octupole requires a counterterm for $J_{3m}$, so that its running depends on $I_{2m}$ even if $J_{3m}$ vanishes at the matching scale. Since $\beta^{JI,E\mathbf L}_{3,2}=\beta^{JI,\mathbf L\mathbf L}_{3,2}=16/15$, Eqs.~(\ref{eq:gammaEL}) and~(\ref{eq:gammaLL}) give $\gamma^{JI}_{3,2;m}=-\frac{16}{15}\sqrt{(9-m^2)/35}\;G^2|\mathbf L|\,\omega^2\big(E-\tfrac12 m|\mathbf L|\,\omega\big)$, nonzero for every $|m|\le2$. Analogous anomalous-dimension matrices govern the mixing of current--current and penguin operators in the $\Delta S=1$ weak Hamiltonian~\cite{Buras:1992tc} and of the flavor-singlet quark and gluon spin-two operators in QCD~\cite{Panagopoulos:2020qcn}.

\section{Conclusions}\label{sec:conclusions}
We have computed the ultraviolet poles of gravitational-wave emission amplitudes at relative order $G^2$ for mass and current source multipoles of arbitrary rank, with one energy and one angular-momentum insertion, as well as two angular-momentum insertions. The infrared pole of the former is the Weinberg phase multiplying the single angular-momentum failed tail, while the latter is infrared finite. By projecting the ultraviolet poles onto radiative moments of definite rank and parity, we have identified the corresponding counterterms. Together with the mass-mass tail-of-tail result of
Ref.~\cite{Almeida:2021jyt}, this completes the ${\cal O}(G^2)$ contribution from the mass and angular momentum insertions to the anomalous-dimension matrix of the multipole moments. The diagonal entries include the corresponding terms in Eq. (23) of \cite{Ivanov:2025ozg}, while the off-diagonal ones govern mixing between multipoles of different ranks.

With the polar axis aligned with $\mathbf L$, the azimuthal number is conserved, and the renormalization group flow acts within each $m$ sector. At linear order in angular momentum it couples mass and current moments of adjacent ranks and adds to the diagonal a term proportional to $m$, equal for mass and current moments. At quadratic order in angular momentum, the evolution also connects moments of the same type whose ranks differ by two, while its couplings between mass and current moments are odd in $m$ and vanish for $m=0$. A source moment that vanishes at a chosen matching scale can consequently acquire a nonzero contribution under RG evolution through its coupling to other moments, as $J_{3m}$ does through $I_{2m}$.

Two limits provide checks of these results. The $E\mathbf L$ pole induced by the source mass quadrupole in the radiative mass quadrupole reproduces the matching-scale dependence used in the 4PN quasicircular waveform~\cite{Trestini:2023wwg,Blanchet:2023sbv}, and the same-rank $E\mathbf L$ term agrees with the black-hole perturbation theory result of Ref.~\cite{Ivanov:2025ozg}. The poles with two angular-momentum insertions, and the mixing between the mass and current multipoles, are obtained here for the first time.
The ultraviolet residues determine the logarithmic scale dependence associated with these interactions. For a quasicircular binary with orbital angular momentum, the mixed energy--angular-momentum and quadratic angular-momentum interactions affect the waveform at relative 4PN and 5PN, respectively. These logarithms provide ingredients for higher-order waveform and flux calculations, which also require source matching and the remaining contributions at the relevant PN order. The coupled renormalization group equations provide a starting point for resumming logarithms when the stationary gravitational field carries angular momentum. Natural extensions are the finite parts of the amplitudes and the solution of the coupled renormalization group equations at fixed $m$.

\begin{acknowledgments}
S.F. acknowledges support from the SwissMAP National Centre of Competence in Research.
A.M. acknowledges support from FAPESP through grants 2023/15479-1 and 2024/10380-0 and thanks the University of Geneva for its hospitality.
R.S. acknowledges support from FAPESP through grants 2022/06350-2 and 2021/14335-0 and from CNPq through grant 310165/2021-0.
Partial support for this work was provided by Southeast University's Start-up Research Fund (RF1028624160).

AI tools were used to assist the
automation of computational codes. All scientific results
were independently verified by the author, who also takes
full responsibility for their interpretation.
\end{acknowledgments}

%\bibliography{../../bibliography}

\end{document}